# Solar Wind Magnetic Spectra Steepen with Interplanetary Discontinuity Abundance across Fluid and Kinetic Scales near Mercury’s Orbit

Xinmin Li[1], Chuanfei Dong[1], Lina Z. Hadid[2], Chi Zhang[1], Jiawei Gao[1], Sae Aizawa[2], Hongyang Zhou[1], and Liang Wang[1]

1. *Center for Space Physics and Department of Astronomy, Boston University, Boston, MA 02215, USA*
2. *Laboratoire de Physique des Plasmas (LPP), CNRS, Observatoire de Paris, Sorbonne Université, Université Paris Saclay, Ecole polytechnique, Institut Polytechnique de Paris, Palaiseau, 91120, France*

Corresponding authors: X. Li (xli8@bu.edu) and C. Dong (dcfy@bu.edu)

# Abstract

Interplanetary discontinuities (IDs) are ubiquitous coherent structures in the solar wind that concentrate strong magnetic gradients and are closely associated with intermittency, reconnection, and plasma heating. Although individual IDs can affect magnetic fluctuations, how ID abundance and magnetic jump influence the magnetic power spectral density (PSD) across the inertial and kinetic ranges remains unclear. For the IDs detected by MESSENGER in the upstream solar wind at 0.31–0.47 AU, the median measured spacecraft-frame crossing time is 2.45 s, and the middle 80% of measured times span 0.45–10.04 s. The mean occurrence rate for this population is 13.29 $hr^{-1}$. We then analyze magnetic power spectra from 8,320 quality-selected one-hour windows and compare spectral slopes across groups with different numbers of IDs. From the lowest to the highest ID-abundance group used in the comparison, the median inertial-range slope steepens from −1.49 to −1.59, while the median kinetic-range slope steepens from −2.69 to −3.29. The mean normalized magnetic jump of IDs generally increases with relative turbulence intensity. At comparable turbulence intensities, larger mean jumps tend to accompany slightly shallower inertial-range spectra but steeper kinetic-range spectra. These distinct trends show how ID abundance and jump amplitude are related to the distribution of magnetic fluctuation energy from inertial to kinetic scales.

# 1. Introduction

The magnetic field power spectral density (PSD) is a fundamental diagnostic of solar wind turbulence because it describes how magnetic fluctuation power is distributed across scales, from the magnetohydrodynamic (MHD) cascade to kinetic-scale energy conversion (Bruno & Carbone 2013; Goldstein, Roberts, & Matthaeus 1995; Tu & Marsch 1995). At MHD scales, inertial-range spectra are generally close to the -3/2 or -5/3 scaling, although their slopes vary among individual solar wind intervals (Boldyrev 2006; Chen et al. 2013; Goldreich & Sridhar 1995; Smith et al. 2006). This variability is even broader above the ion-scale break, where kinetic-range slopes extend from approximately -2.5 to -4.0 (Alexandrova et al. 2012; Alexandrova et al. 2009; Huang et al. 2021; Sahraoui et al. 2013). A range of physical factors may contribute to this variability. In particular, spectral slopes have been found to vary with Alfvénicity and turbulence imbalance (Bowen et al. 2018; McIntyre, Chen, & Larosa 2023), anisotropy (Horbury, Forman, & Oughton 2008), compressibility (Kiyani et al. 2013), plasma conditions (Bruno & Trenchi 2014; Franci et al. 2016; Hadid, Sahraoui, & Galtier 2017; Smith, et al. 2006), and heliocentric distance (Chen et al. 2020; Duan et al. 2020; Li et al. 2026a; Zhao et al. 2022). Examining their effects on the PSD helps reveal how they influence the distribution and transfer of turbulent energy across scales.

Solar wind turbulence is intrinsically intermittent, with its strongest magnetic fluctuations concentrated in localized coherent structures (Matthaeus et al. 2015; Salem et al. 2009). Interplanetary discontinuities (IDs) are ubiquitous coherent structures in the solar wind and can influence its turbulent evolution (Greco et al. 2008; Greco et al. 2009; Liu et al. 2022; Tsurutani & Smith 1979; Zhang et al. 2008). Their strong magnetic gradients are associated with intense current sheets and enhanced intermittency, creating favorable conditions for magnetic reconnection, localized energy conversion, and plasma heating (Li et al. 2022a; Osman et al. 2014; Osman et al. 2012; Phan et al. 2010; Wang et al. 2023a; Zhang et al. 2026). Reconnection within these current sheets may also modify the turbulent energy cascade (Dong et al. 2018; Dong et al. 2022; Li et al. 2025; Li et al. 2022b). In turn, the properties of current sheets have been found to vary with local turbulence conditions (Shaikh et al. 2026a).

The magnetic PSD provides a complementary view of the relationship between IDs and the surrounding turbulence, and several studies have used it to examine how discontinuities are related to both spectral slopes and magnetic power. Earlier work found that inertial-range spectra remain close to the -3/2 scaling in intervals without identified IDs but steepen toward -5/3 when IDs are abundant (Li et al. 2011). Strong IDs have been estimated to contribute approximately half of the measured magnetic power in the inertial range (Borovsky 2010). ID properties have also been linked to the spectral break between the inertial and kinetic ranges. Increasing current sheet thickness shifts the break toward lower frequencies (Borovsky & Podesta 2015). This may reflect the role of electron tearing (or magnetic reconnection), which disrupts current sheets at a critical thickness and thereby helps set the scale of the transition from the inertial to the kinetic range (Shaikh et al. 2026b). These studies establish a close relationship between IDs and the magnetic spectrum, while the dependence of inertial- and kinetic-range slopes on ID abundance and magnetic jump remains less well characterized.

The MErcury Surface, Space ENvironment, GEochemistry, and Ranging (MESSENGER) mission’s (Slavin et al. 2007) observations of the upstream solar wind near Mercury, spanning heliocentric distances of 0.31–0.47 AU, provide an opportunity to investigate solar wind turbulence across both the inertial and kinetic ranges in the inner heliosphere. We find that intervals containing more IDs exhibit steeper spectra in both ranges, whereas at comparable turbulence intensities, larger mean magnetic jumps tend to accompany slightly shallower inertial-range spectra but steeper kinetic-range spectra. These results support an important role for IDs in shaping the multiscale distribution of magnetic fluctuation energy from fluid to kinetic scales.

## 2. Data and Methods

### 2.1 MESSENGER Data and Solar Wind Intervals

We use 20 Hz magnetic field measurements from the MESSENGER Magnetometer (MAG) (Anderson et al. 2007) during the 2011–2015 orbital phase. The upstream solar wind intervals are selected using the published catalog of MESSENGER bow shock and magnetopause crossings (Philpott et al. 2020). We remove 30 min from both ends of each solar wind interval to reduce boundary-timing uncertainty and contamination from Mercury’s magnetosphere and near-shock disturbances, including the foreshock.

### 2.2 Identification of Interplanetary Discontinuities

We identify IDs using the method developed by Liu, et al. (2022). For each trial center $t_c$, the pre-event, central, and post-event windows are $[t_c - T, t_c - T/2], [t_c - T/2, t_c + T/2], [t_c + T/$ $2, t_c + T]$, respectively. For any window, $\sigma = [\mathrm{var}(B_x) + \mathrm{var}(B_y) + \mathrm{var}(B_z)]^{1/2}$ is defined, where $\mathrm{var}(B_k)$ is the variance of magnetic field component $B_k$. Thus, $\sigma$ measures the combined variability of the three components. The quantities $\sigma_{\mathrm{pre}}$, $\sigma_{\mathrm{mid}}$, and $\sigma_{\mathrm{post}}$ denote the values calculated for the three intervals, while $\sigma_{\mathrm{pre+post}}$ is evaluated after concatenating the pre- and post-event samples. The original criteria are

$$\frac{\sigma_{\mathrm{mid}}}{max(\sigma_{\mathrm{pre}}, \sigma_{\mathrm{post}})} > 2, \frac{\sigma_{\mathrm{pre+post}}}{\sigma_{\mathrm{pre}} + \sigma_{\mathrm{post}}} > 1, \frac{|\Delta \vec{B}|}{B_{\mathrm{bg}}} > 0.10,$$

where $\Delta \vec{B} = \vec{B}(t_c + T/2) - \vec{B}(t_c - T/2)$, and $B_{\mathrm{bg}} = \langle |\vec{B}| \rangle_{\mathrm{pre+post}}$. The first two criteria identify abrupt changes relative to surrounding fluctuations, and the third requires a finite magnetic jump. Repeated detections at the same T are merged when their centers differ by less than T/2. Detections across different T values are then merged when their centers differ by less than half the smaller T, with the smaller T retained.

For the 20 Hz MESSENGER data, we use $T = 15$, 30, and 60 s and scan with a step of $T/4$. To reduce sensitivity to individual samples, the endpoint difference in the third condition is replaced by the difference between the mean magnetic field vectors in the two side windows, $\Delta \vec{B} = \langle \vec{B} \rangle_{\mathrm{post}} - \langle \vec{B} \rangle_{\mathrm{pre}}$.

Previous observations indicate that large directional changes are associated with strong discontinuities, whereas small rotations overlap with turbulence fluctuations (Borovsky 2010; Borovsky & Podesta 2015). We therefore increase the threshold $\frac{|\Delta \vec{B}|}{B_{\mathrm{bg}}}$ from 0.10 to 0.30, raising the minimum rotation angle for a constant-magnitude directional change from 5.7° to 17.2°. This stricter threshold reduces contamination by weak turbulent rotations and focuses the analysis on more clearly defined discontinuities. We further require the normalized magnetic variability ($\frac{\sigma_{\mathrm{pre}}}{|\langle \vec{B} \rangle_{\mathrm{pre}}|}$ and $\frac{\sigma_{\mathrm{post}}}{|\langle \vec{B} \rangle_{\mathrm{post}}|}$) in each side window to be less than 0.20. This criterion ensures relatively stable magnetic conditions on either side of each candidate and prevents local substructures embedded within an extended wave packet or strongly fluctuating interval from being misidentified as independent discontinuities.

## 2.3 Spectral Analysis

Each solar wind interval is divided into complete one-hour windows with a 30 min step (50% overlap). For each window, the PSD of each magnetic-field component is estimated by Welch averaging (Welch 1967) using 20 min segments with 50% overlap, and each segment is linearly detrended and multiplied by a Hann window. The trace PSD is the sum of the three component PSDs and is logarithmically binned from 10-3 to 5 Hz at 30 bins per frequency decade using the geometric mean power in each bin.

To identify spectral breaks and determine the spectral slopes, we apply the fitting procedure used in our previous work (Li, et al. 2026a; Li et al. 2026b). Each spectrum is fitted with a double power-law model in log-log space over $0.01 < f < 5$ Hz. For each candidate break, the break bin and two neighboring bins on either side are excluded when determining the low- and high-frequency slopes. At least 10 points are required on each side, and the candidate break that minimizes the combined residual sum of squares is selected. Consistent with our previous analysis of the same MESSENGER solar wind data set, the fitted breaks occur near 0.9 Hz and vary slightly with Mercury–Sun distance, separating the inertial and kinetic ranges (Li, et al. 2026a).

Fit quality is then evaluated over all frequency bins, including the five bins surrounding the break. We retain only double-power-law spectra satisfying $r_{\mathrm{low}} \leq -0.98, r_{\mathrm{high}} \leq -0.98, \mathrm{RMSE}_{\mathrm{all}} < 0.12$. Here, $r_{\mathrm{low}}$ and $r_{\mathrm{high}}$ are the Pearson correlation coefficients in log–log space, and $\mathrm{RMSE}_{\mathrm{all}}$ is the root-mean-square logarithmic residual over the full fitting range. These thresholds exclude spectra that are not adequately represented by a double power law. They are chosen to balance fit reliability against the number of intervals retained for statistical analysis. Modest variations in these thresholds change the sample size but not the reported trends or conclusions. The final sample contains 8,320 one-hour windows (X. Li 2026).

## 3. Results

### 3.1 Discontinuity Occurrence and Crossing Times

Applying the procedure described in Section 2.2 to upstream solar wind intervals totaling 18,347.92 hr, we identify 243,849 IDs (X. Li 2026), corresponding to a mean occurrence rate of 13.3 $hr^{-1}$.

We estimate the discontinuity normal $N$ using minimum variance analysis (MVA) (Sonnerup & Scheible 1998). Following Liu et al. (2022b), we require $\lambda_M/\lambda_N > 3$ to improve the reliability of the normal estimate, where $\lambda_M$ and $\lambda_N$ are the intermediate and minimum eigenvalues, respectively. 141,800 IDs meet this criterion and are retained for classification. Following Smith (1973), we classify events using $|B_N|/B_{\mathrm{bg,c}}$ and $\Delta|B|/B_{\mathrm{bg,c}}$, where $|B_N| = (|B_{\mathrm{pre},N}| + |B_{\mathrm{post},N}|)/2$, $B_{\mathrm{bg,c}} = (|\vec{B}_{\mathrm{pre}}| + |\vec{B}_{\mathrm{post}}|)/2$, and $\Delta|B| = ||\vec{B}_{\mathrm{post}}| - |\vec{B}_{\mathrm{pre}}||$. Tangential discontinuities (TDs) satisfy $|B_N|/B_{\mathrm{bg,c}} < 0.2$ and $\Delta|B|/B_{\mathrm{bg,c}} > 0.2$. Rotational discontinuities (RDs) satisfy $|B_N|/B_{\mathrm{bg,c}} > 0.4$ and $\Delta|B|/B_{\mathrm{bg,c}} < 0.2$. Events with $|B_N|/B_{\mathrm{bg,c}} < 0.4$ and $\Delta|B|/B_{\mathrm{bg,c}} < 0.2$ could be either TDs or RDs but cannot be distinguished unambiguously using these magnetic criteria and are therefore labeled EDs. All remaining events that satisfy neither the TD nor RD criteria are labeled NDs.

This classification assigned 83.4% of the events to the RD category, 10.8% to the ED category, 3.7% to the TD category, and 2.1% to the ND category. The predominance of RDs is consistent with previous solar wind surveys (Di Bartolomeo et al. 2025; Liu et al. 2021; Liu, et al. 2022; Neugebauer et al. 1984). However, recent multispacecraft comparisons show that anisotropic magnetic fluctuations in the solar wind can cause MVA to misidentify the discontinuity normal, even when the $\lambda_M/\lambda_N$ is large (Wang et al. 2024). The estimated RD fraction is therefore subject to substantial uncertainty. Moreover, the large imbalance in sample size among the assigned classes makes a reliable comparison of their spectra difficult. We therefore use the full ID catalog without the MVA threshold or any division by type.

The three detection window lengths (T=15, 30, and 60 s) set the timescales over which we search for IDs, not their crossing times. To estimate the crossing time, we apply MVA (Sonnerup & Scheible 1998) to the central window and project the magnetic field onto its maximum-variance direction, L. The pre- and post-event means of this component, $\mathrm{B_L}$, define the total change. The elapsed time between the 10% and 90% levels of that change gives the spacecraft-frame crossing time. The measured crossing times span approximately 0.05–59.6 s, with a median of 2.45 s and about 80% of the events falling between 0.45 and 10.04 s (Figure 1). A previous study of solar wind turbulence near Mercury’s orbit places the spectral break between the inertial and kinetic ranges at approximately 0.89 Hz (Li, et al. 2026a), corresponding to a period of 1.12 s. The crossing-time distribution extends to both shorter and longer times than this period, suggesting that IDs may contribute to the measured spectra in both the inertial and kinetic ranges.

## 3.2. Spectral Slopes and Discontinuity Abundance

Figure 2 presents two representative one-hour intervals with low and high ID abundance. The interval on 2012 March 19 contains two identified IDs (Figures 2(a) and 2(b)), whereas the interval on 2013 July 27 contains 23 IDs (Figures 2(c) and 2(d)). Compared with the low-ID interval, the high-ID interval exhibits frequent abrupt changes in the magnetic field components, whereas the variations in |B| remain comparatively modest, indicating that many of these changes are primarily directional.

Figure 2(e) shows the corresponding magnetic PSDs. The fitted spectral ranges below and above the break frequency correspond to the inertial and kinetic ranges, respectively. The low-ID interval (blue lines) has inertial- and kinetic-range slopes of −1.42 and −2.71, respectively, with a break frequency of 0.48 Hz. The corresponding slopes for the high-ID interval (red lines) are −1.54 and −3.21, with a break frequency of 0.52 Hz. Thus, the high-ID interval exhibits steeper spectra in both ranges.

To examine how the magnetic spectral properties vary with ID abundance, we divide the 8,320 one-hour windows into five groups according to the number of IDs in each window. Figure 3(a) shows the resulting distribution: 1,241 windows (14.9%) contain 0–10 IDs, 2,065 (24.8%) contain 11–20 IDs, 2,488 (29.9%) contain 21–30 IDs, 1,699 (20.4%) contain 31–40 IDs, and 827 (9.9%) contain more than 40 IDs. Each of the first four groups contains more than 1,000 windows, whereas the >40 ID group contains fewer windows and spans a broader range of ID counts. We therefore restrict the spectral comparisons by ID abundance to the first four groups.

Figure 3(b) presents the inertial- and kinetic-range slope distributions for all selected windows. The inertial-range slope has a median of −1.54 and an interquartile range of −1.63 to −1.44, remaining close to the −3/2 scaling previously observed near Mercury’s orbit (Huang et al. 2020; Li, et al. 2026a). The kinetic-range distribution is substantially broader, with a median of −3.11 and an interquartile range of −3.66 to −2.62. Figures 3(c) and 3(d) show the distributions of the inertial- and kinetic-range slopes for the four ID-number groups. The violin widths represent probability density, the capped vertical lines span the interquartile range, and the dots mark the medians. The inertial-range distributions shift toward more negative values as ID number increases, and the median slopes are −1.49, −1.48, −1.54, and −1.59 for the 0–10, 11–20, 21–30, and 31-40 groups, respectively. The first two groups are nearly identical, whereas clear steepening appears above 20 IDs. In the kinetic range, the median slope steepens successively from −2.69 to −3.06, $-3.25$, and $-3.29$ across the four groups. Although the distributions partially overlap, the median slope changes more from the lowest- to the highest-ID group in the kinetic range than in the inertial range. Thus, increasing ID abundance is associated with spectral steepening in both the inertial and kinetic ranges.

Because magnetic spectral slopes evolve with Mercury–Sun distance, particularly in the kinetic range (Li, et al. 2026a), it is necessary to determine whether the relationship between ID number and spectral slope shown in Figure 3 is simply produced by differences in the radial sampling of the four ID-number groups. We divide the observations into six Mercury–Sun distance bins between approximately 0.31 and 0.47 AU. Figure 4(a) shows the total ID occurrence rate together with the occurrence rates of the four ID classes. Overall, the ID occurrence rate shows no pronounced radial trend over 0.31–0.47 AU, ranging from 13.4 to 15.4 $hr^{-1}$ in the first five distance bins and falling to 11.4 $hr^{-1}$ in the outermost bin (0.44–0.47 AU).

Figure 4(b) shows the radial variation of the spectral slopes for all selected windows. The inertial-range slope remains nearly constant at approximately $-1.54$, whereas the kinetic-range slope becomes shallower from approximately $-3.25$ in the innermost bin to $-3.00$ in the outermost bin. These trends agree with the radial evolution previously reported for the upstream solar wind near Mercury (Li, et al. 2026a). Figures 4(c) and 4(d) separate radial evolution from the dependence on ID abundance. Variation along each curve represents radial evolution at a fixed ID number group, whereas differences among the curves at a given distance represent the dependence on ID abundance under similar radial conditions. In the inertial range (Figure 4(c)), the median slopes vary little with Mercury–Sun distance. Within each distance bin, the 0–10 and 11–20 ID groups have similar median slopes, whereas the spectra are steeper in the 21–30 group and steeper still in the 31–40 group. In the kinetic range, the slopes become shallower with increasing distance, yet windows containing more IDs still generally have more negative slopes within the same radial bin. The relationship in Figure 3 is therefore not a by-product of radial sampling but a distinct dependence on local ID abundance.

### 3.3. Spectral Slopes and Magnetic Jump Amplitude

In addition to ID abundance, we examine how the magnitude of the magnetic jumps across IDs is related to spectral slope. Previous observations show that the magnetic shear across current sheets tends to increase with local turbulence intensity (Shaikh, et al. 2026a). We therefore first examine how the mean magnetic jump varies with turbulence intensity in our sample. Of the 8,320 one-hour windows, we exclude the 79 without IDs because their mean jump is undefined. For each of the remaining 8,241 windows, we divide the root-mean-square (RMS) amplitude of magnetic field fluctuations by the mean magnetic field magnitude as a proxy for relative turbulence intensity. We normalize the mean magnitude of the ID vector jumps by the same mean field magnitude.

Figure 5(a) shows that the mean normalized jump generally increases with relative turbulence intensity, despite substantial scatter among individual windows. The median normalized jump rises from 0.41 to 0.67 as the median relative turbulence intensity increases from 0.23 to 0.74, with little further change in the highest-intensity bin. This overall increase is qualitatively consistent with the finding that current sheets in more strongly fluctuating solar wind tend to exhibit larger magnetic shear angles (Shaikh, et al. 2026a).

Because jump amplitude and turbulence intensity vary together, we compare spectral slopes across jump amplitudes at comparable turbulence intensities. Figures 5(b) and 5(c) show the median inertial-range and kinetic-range slopes in bins defined by relative turbulence intensity and mean normalized jump. We compare only bins containing at least 30 windows. At comparable turbulence intensities, larger mean jumps tend to accompany slightly shallower inertial-range spectra, although the trend is weak. The opposite tendency is clearer in the kinetic range, where spectra generally steepen with increasing mean jump.

At comparable mean jumps, the inertial-range spectra tend to steepen as turbulence intensity increases. This trend is clearer at larger jumps, whereas the slopes vary less systematically at smaller jumps. The kinetic-range variation is more complex: in several mean-jump bins, the spectra steepen from low to intermediate turbulence intensities and then become shallower at higher intensities. Overall, at comparable turbulence intensities, larger mean jumps tend to accompany slightly shallower inertial-range spectra but steeper kinetic-range spectra. At comparable mean jumps, inertial-range spectra tend to steepen with increasing turbulence intensity, whereas kinetic-range spectra are often steepest at intermediate intensities. Further work is needed to determine how turbulence intensity modulates these relationships.

## 4. Discussion and Conclusions

Using MESSENGER observations of the upstream solar wind near Mercury, we examine how the abundance and magnetic jump amplitudes of interplanetary discontinuities (IDs) relate to spectral slopes in the inertial and kinetic ranges. We first identify abrupt magnetic field changes using search windows of 15, 30, and 60 s, allowing us to detect IDs over a range of time scales rather than targeting a single scale. The mean occurrence rate of 13.29 $hr^{-1}$ at 0.31–0.47 AU is lower than the approximately 47 $hr^{-1}$ reported at 0.17–0.24 AU by Parker Solar Probe (Lotekar et al. 2022), but higher than the rates of about 6 $hr^{-1}$ at 1 AU (Vasko et al. 2021; Vasko et al. 2022) and 1.1–1.3 $hr^{-1}$ at 5 AU (Vasko et al. 2024; Zhang et al. 2025). This ordering is consistent with the decrease in ID occurrence rate with heliocentric distance reported by Zhang, et al. (2025).

Short-duration discontinuities are often more numerous than longer-duration events, so a survey that does not resolve brief magnetic transitions can underestimate the occurrence rate. In the near-Sun survey, which used magnetic field measurements at 73–290 samples $s^{-1}$, more than 85% of the selected current sheets had durations shorter than 0.5 s (Lotekar, et al. 2022). In our MESSENGER sample, the middle 80% of the measured crossing times lie between 0.45 and 10.04 s (Figure 1). At 5 AU, the Ulysses survey used magnetic field data at 1 s resolution and reported temporal half-thicknesses predominantly between 1 and 60 s (Vasko, et al. 2024; Zhang, et al. 2025). These time measures are not directly equivalent, but the comparison illustrates that differences in sampling cadence and detection criteria, as well as heliocentric distance, can contribute to the differences in reported rates.

An earlier study showed that inertial-range spectra are close to $-3/2$ in intervals without identified discontinuities but steepen toward $-5/3$ when discontinuities are abundant (Li, et al. 2011). Rather than contrasting only intervals with and without discontinuities, our observations show that the spectral slope varies systematically with the number of IDs. The median inertial-range slope remains near $-1.5$ at low ID abundance and steepens to $-1.59$ in intervals containing 31-40 IDs. The high-ID slope in our study is shallower than the value reported by Li, et al. (2011). This difference may reflect the different heliocentric distances of the two studies, because their observations were obtained near 5 AU, whereas our intervals are located at 0.31-0.47 AU, where inertial-range spectra are generally shallower (Li, et al. 2026a). We further show that the dependence on ID abundance extends into the kinetic range, which has received little attention in previous studies. The median kinetic-range slope steepens progressively from -2.69 in the lowest-ID group to -3.29 in the highest-ID group.

The spectral slopes also vary with the magnetic jump. At comparable turbulence intensities, larger mean magnetic jumps tend to accompany slightly shallower inertial-range spectra but steeper kinetic-range spectra, although these trends are not uniform across all fluctuation levels (Figure 5). A previous study found that, in intervals dominated by a single intermittent structure, the inertial-range slope steepens continuously toward −2 as the associated magnetic jump becomes stronger (Wang et al. 2023b). In that study, the intervals were selected around the dominant structure, so a stronger central jump could increasingly shape the measured PSD, bringing its fitted slope closer to the −2 value of an ideal sharp jump (Borovsky & Burkholder 2020; Li, et al. 2026b). In our study, the intervals are defined independently of ID occurrence, and the IDs appear as localized structures within the turbulence. The relationship between IDs and spectral slope therefore describes differences among turbulent intervals, rather than the increasing spectral dominance of one isolated structure. Moreover, an idealized sharp jump produces a spectral slope of -2. Such a contribution could steepen an inertial-range spectrum near -3/2, but would tend to flatten a kinetic-range spectrum already steeper than −2. The overall trends in Figure 5 are opposite to those expected from this simple superposition. Instead, the relationship between jump amplitude and spectral slope likely reflects differences in the properties of the turbulence in which the IDs are embedded.

The association between ID abundance and spectral slope also does not establish a causal direction. Embedded IDs may actively modify the surrounding turbulence by altering energy transfer across scales (Dong, et al. 2022) and enhancing localized energy conversion or dissipation (Li, et al. 2022a; Osman, et al. 2014; Osman, et al. 2012), thereby changing its magnetic spectrum. Alternatively, IDs may occur preferentially in intervals where the background turbulence already exhibits steeper spectra, since their formation and properties may depend on local turbulence intensity and plasma conditions (Shaikh, et al. 2026a). The magnetic-field measurements alone cannot distinguish between these two possibilities. In either case, our results show that ID abundance is closely related to the spectral properties of solar wind turbulence. The physical interpretation may also depend on ID type. In ideal MHD, RDs are Alfvénic rotational structures, whereas TDs are tangential current sheets that may separate plasmas with different magnetic and thermodynamic properties (Smith 1973). Their relationships with energy conversion and dissipation may therefore differ (Zhang et al. 2015). Because single-spacecraft magnetic field measurements alone cannot reliably distinguish RDs from TDs and the assigned classes have highly unequal sample sizes, we do not separate IDs by type in the spectral analysis. Whether the abundance of either type is systematically related to spectral slope remains unresolved. Moreover, other solar wind properties, such as flow speed and plasma beta, may affect both ID occurrence and the magnetic spectrum. Because continuous plasma measurements are unavailable for the full data set, we cannot determine how much these properties contribute to the observed relationship. Further studies combining magnetic-field and plasma measurements are needed to examine how ID thickness and solar wind conditions are related to the spectral properties.

In summary, greater ID abundance is associated with steeper magnetic spectra in both the inertial and kinetic ranges, with a larger change in the kinetic range. At comparable turbulence intensities, larger mean magnetic jumps tend to accompany slightly shallower inertial-range spectra but steeper kinetic-range spectra. These results show that the distribution of magnetic fluctuation energy across scales varies with both the number and strength of embedded IDs.

## Acknowledgments

This work is supported by NASA grant 80NSSC23K0894, DOE grant DE-SC0024639, and the Alfred P. Sloan Research Fellowship. We thank the entire MESSENGER team and instrument principal investigators for providing and calibrating the data. The calibrated MESSENGER MAG magnetic field data were obtained from the NASA Planetary Data System (Korth 2021) . Mercury’s position and spacecraft ephemerides were calculated using the SPICE toolkit (https://naif.jpl.nasa.gov/naif/toolkit.html)

# Figures and Figure Captions

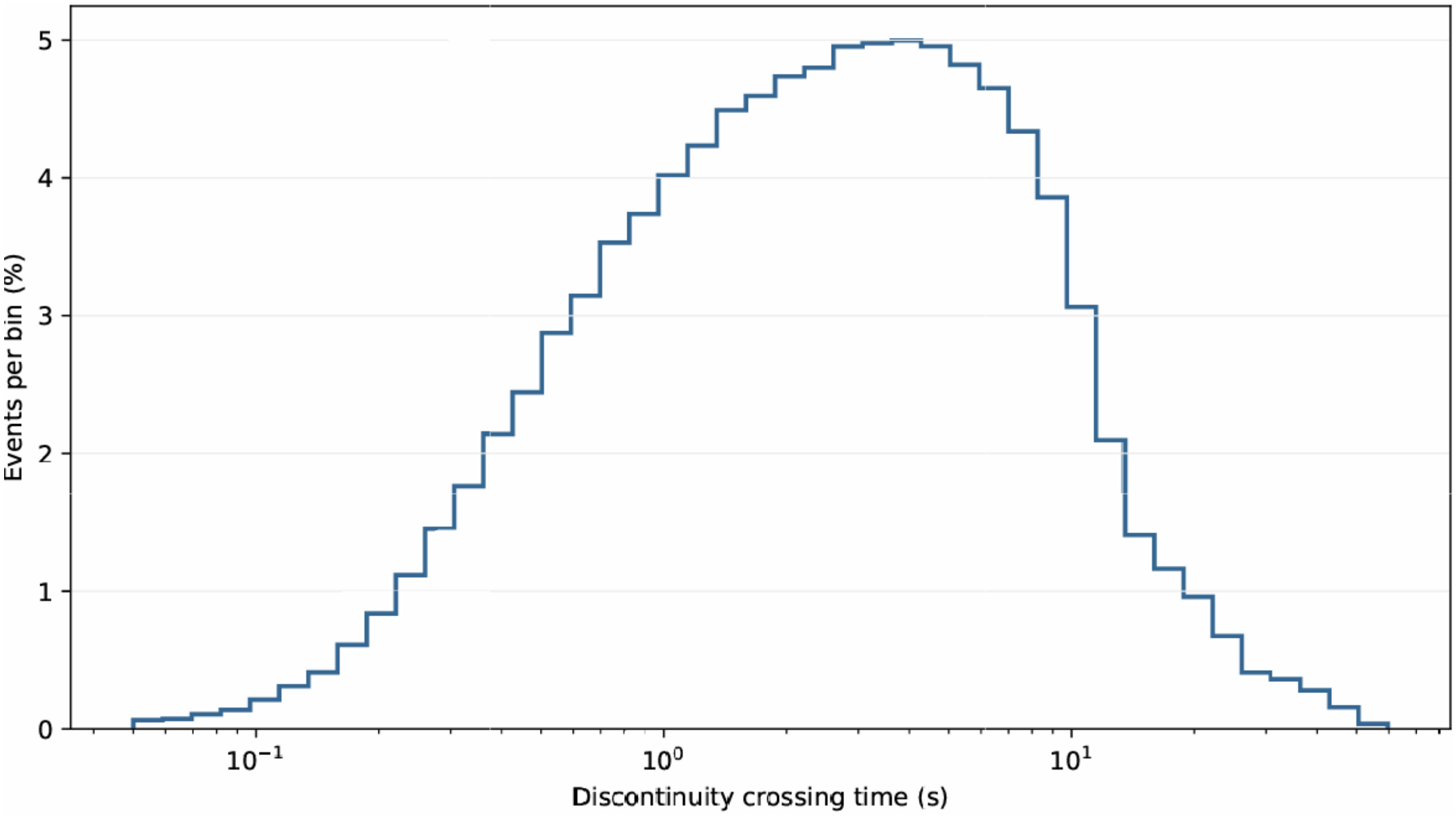

**Figure 1. Distribution of spacecraft-frame ID crossing times.** For each ID, the crossing time is the elapsed time between the 10% and 90% levels of the change in $B_L$, the magnetic field component along the maximum-variance direction. Each logarithmically spaced bin shows the percentage of measured events in that bin.

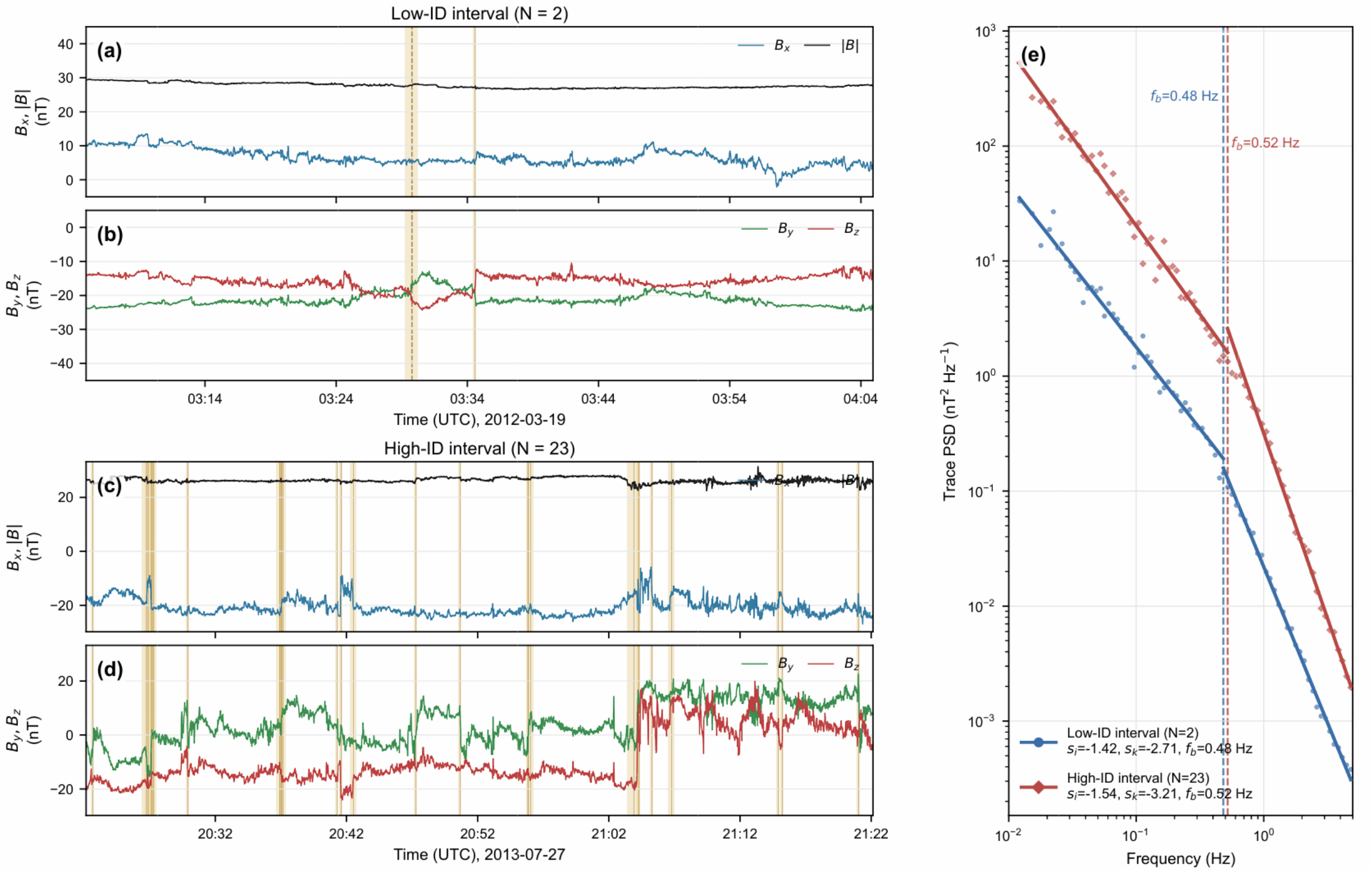

**Figure 2. Representative one-hour solar wind intervals with low and high ID abundance.** (a) $B_x$ and $|B|$ and (b) $B_y$ and $B_z$ for the low-ID interval on 2012 March 19 (two IDs). (c)–(d) Same as (a)–(b) for the high-ID interval on 2013 July 27 (23 IDs). Gold shading marks the ID detection windows. (e) Corresponding trace magnetic power spectral densities (PSDs) and double power-law fits. Dashed vertical lines mark the fitted break frequencies.

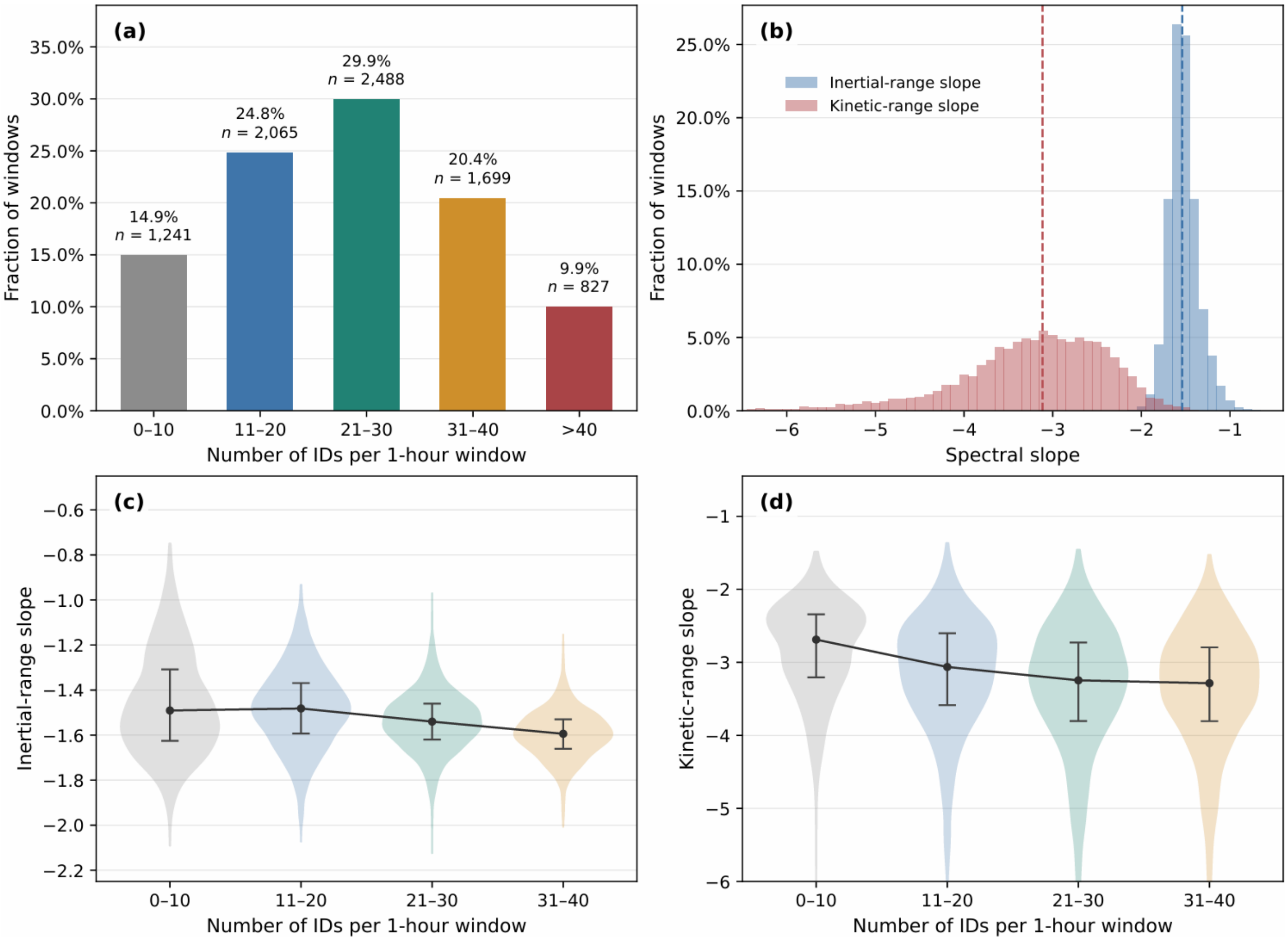

**Figure 3. ID counts and magnetic spectral slopes in one-hour windows.** (a) Number and fraction of all 8,320 quality-selected windows in the five ID-count groups. (b) Inertial- and kinetic-range slope distributions for the 7,493 windows in the first four groups, with a slope bin width of 0.1. Dashed lines mark the medians. (c)–(d) Inertial- and kinetic-range slope distributions, respectively, for the four retained groups. Violin widths represent probability density, dots mark medians, and capped vertical lines span the 25th–75th percentiles.

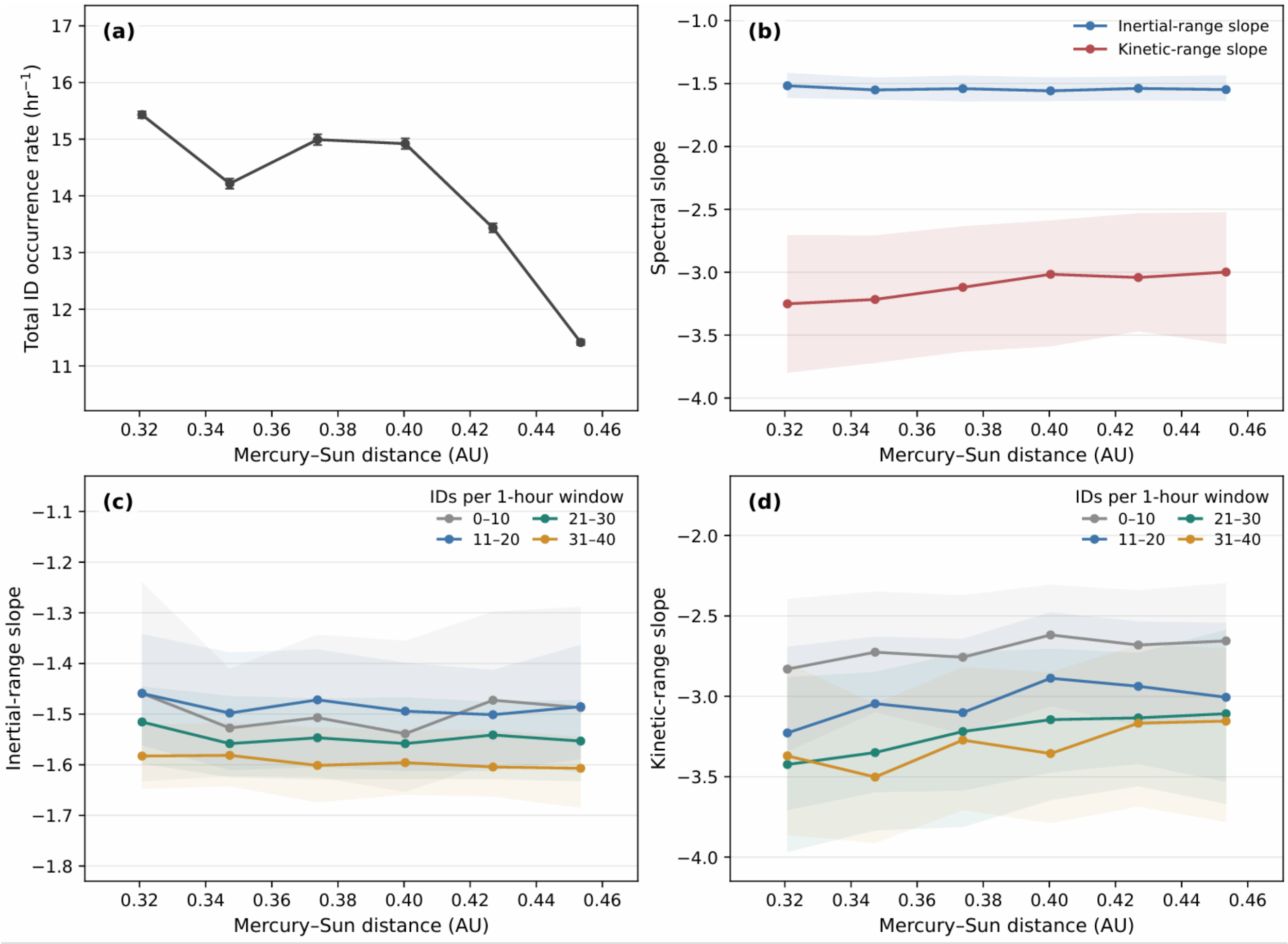

**Figure 3. Radial dependence of ID occurrence and magnetic spectral slopes.** (a) Total ID occurrence rates in six Mercury-Sun distance bins. (b) Median low- and high-frequency slopes for all selected windows. (c)-(d) Median low- and high-frequency slopes for the four ID-number groups. Shading in (b)-(d) shows the interquartile range.

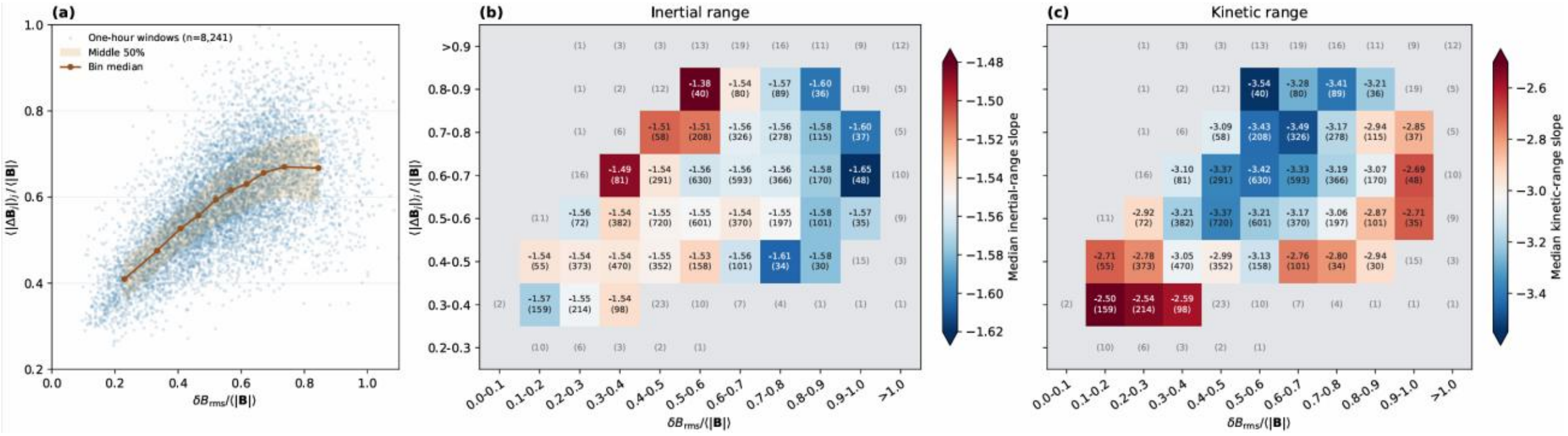

**Figure 5. Magnetic jump amplitude, relative turbulence intensity, and spectral slopes.** (a) Mean normalized magnetic jump, $\langle|\Delta\vec{B}_j|\rangle_j/\langle|\vec{B}|\rangle$, versus relative turbulence intensity, $\delta B_{rms}/\langle|\vec{B}|\rangle$, for the 8,241 one-hour windows containing at least one ID. Here $\Delta\vec{B}_j$ is the post-event minus pre-event mean magnetic field vector for ID $j$, and $\delta B_{rms}$ is the root-mean-square amplitude of magnetic field fluctuations. Both quantities are normalized by the mean magnetic field magnitude of the same one-hour window. In (a), the connected dots show bin medians, and shading spans the 25th–75th percentiles. (b)–(c) Median inertial- and kinetic-range slopes, respectively, in bins of relative turbulence intensity and mean normalized jump. Colored cells contain at least 30 windows; numbers in parentheses give the window counts.